\documentclass{openjournal}
\usepackage{graphicx} 
\usepackage{xcolor}
\usepackage{hyperref}
\definecolor{linkcolor}{rgb}{0.0,0.3,0.5}
\hypersetup{colorlinks=true, linkcolor=linkcolor, citecolor=linkcolor,
  filecolor=linkcolor, urlcolor=linkcolor}
\usepackage{orcidlink}
\renewcommand{\ApjSectionpenalty}{10000}
\makeatletter
\def\frontmatter@title@below{\vspace*{-2.63\baselineskip}\vspace*{0.25in}}
\makeatother

\begin{document}

\title{Comparing the Standards of Evidence for Recent Life Detection Claims}
\author{Jacob Haqq-Misra\orcidlink{0000-0003-4346-2611}}
\email{jacob@bluemarblespace.org}
\affiliation{Blue Marble Space, 600 1st Avenue, 1st Floor, Seattle, Washington 98104, USA}

\begin{abstract}
This paper applies the five questions of the standards of evidence framework developed by \cite{meadows2022community} to eleven biosignature and technosignature claims made between 1906 and 2024. None of the eleven claims has ruled out abiotic sources or been supported by independent lines of evidence. Only the canals of Mars, the radio signal BLC-1, and several Dyson sphere candidates have been refuted, in each case because the signal was inauthentic or misidentified rather than through a test of the hypothesis that life produced it. The other eight claims remain open: five are testable with further observations (the Viking Labeled Release experiment, phosphine on Venus, photographic plate transients, dimethyl sulfide on K2-18 b, and spider pulsars as stellar engines) and three are stranded without any decisive test at present (the Wow! signal, ALH 84001, and 1I/'Oumuamua). Claims with identical answers to the questions show different outcomes, so the original five questions do not indicate whether a claim has been, or can be, resolved. This paper suggests a falsification-based revision of these questions that asks which abiotic sources have been tested and excluded, what observation would refute the claim, and whether the life hypothesis has made a prediction that could have failed. The answers to the last two revised questions distinguish the refuted, testable, and stranded claims in all eleven cases. Many claims of life detection may never be resolved, and disagreement over such claims will continue to reflect subjective priors more than evidence. Stating in advance what observation would refute each future claim can improve the prospects for eventually finding life.
\end{abstract}


\maketitle

\section{Introduction}

Has evidence of extraterrestrial life already been discovered? Claims that the answer is ``yes'' have a long history. \cite{lowell1906mars} famously argued that the linear features observed on the surface of Mars were canals constructed by an intelligent civilization. Some members of the Viking mission team interpreted the results returned by the landers in 1976 as evidence of martian microbes \citep{levin1976viking}. \cite{mckay1996search} reported possible microfossils in a martian meteorite. Radio searches for extraterrestrial intelligence have likewise produced candidate signals, such as the ``Wow!'' signal detected in 1977 \citep[see][]{mendez2025arecibo}. New telescopes, surveys, and digitized archives have contributed to a number of claims in the past decade, including phosphine in the clouds of Venus \citep{greaves2021phosphine}, dimethyl sulfide in the atmosphere of the exoplanet K2-18 b \citep{madhusudhan2023carbon}, and a possible technological origin for the interstellar object 1I/'Oumuamua \citep{loeb2022possibility}. Other recent examples include transient events on photographic plates taken before the launch of the first artificial satellites \citep{villarroel2021exploring}, candidate Dyson spheres around nearby stars \citep{suazo2024project}, and the suggestion that some binary pulsars could be technological systems used to travel between stars \citep{vidal2024spider}. Each of these claims attracted considerable attention within the scientific community and in the media, but none has been accepted as a detection of life.

Some of these claims describe a potential \textit{biosignature}, which is a substance, object, or pattern whose origin requires a biological agent (e.g., a biogenic gas in a planetary atmosphere or a fossil in a rock) \citep{desmarais2008nasa,schwieterman2018exoplanet}. Others describe a potential \textit{technosignature}, which is any remotely detectable evidence of technology (e.g., a narrowband radio transmission or the waste heat from a large structure) \citep{wright2022case}. The interpretation of any such claim is limited by the fact that life on Earth is the only example available for comparison. This makes it difficult to know whether an observed signal requires life or could instead be explained by some abiotic process that has not yet been considered \citep{vickers2023confidence}. Claims of life detection are often met with the maxim that ``extraordinary claims require extraordinary evidence,'' but this maxim offers little guidance about what kind of evidence would be sufficient \citep{deming2016extraordinary}, or about how a claim should be communicated while that evidence is still being gathered.

The astrobiology and SETI communities have responded to this problem by developing frameworks for evaluating and communicating claims of life detection. The ladder of life detection \citep{neveu2018ladder} organizes the measurable features of life into a hierarchy according to the strength of evidence that each would provide. The confidence of life detection (CoLD) scale proposed by \cite{green2021call} describes a progression of seven levels that begins with the detection of a signal known to be produced by life on Earth and ends with the confirmation of a predicted biological signal through follow-up observations. For technosignatures, the Rio scale \citep{forgan2019rio} rates the credibility and significance of a claimed detection, and the SETI post-detection protocols \citep{garrett2025seti} describe how a candidate signal should be validated and announced. Another such effort is the standards of evidence framework reported by \cite{meadows2022community}, which was developed through a community workshop and poses five questions to be asked of any claimed biosignature:
\begin{itemize}
    \item Q1: Have you detected an authentic signal? Have you authenticated your signal, and is it statistically significant? Have you ruled out artifacts from the measurement, preprocessing, and/or analysis process that might mimic a real signal?
    \item Q2: Have you adequately identified the signal? Have you adequately ruled out other potential sources for this signal? For example, have you ruled out contamination in the environment or other real phenomena that could produce a similar signal?
    \item Q3: Are there abiotic sources for your detection? Is it likely that there is a current or past environmental process, other than life, that could be producing this signal? Have you ruled out these potential false positives for the biosignature?
    \item  Q4: Is it likely that life would produce this expression in this environment? Given what we know about the likely environment that an organism is operating in, or would have operated in, does it make physical and chemical sense that life would produce this potential biosignature?
    \item Q5: Are there independent lines of evidence to support a biological (or nonbiological) explanation? Are there other measurements that provide additional evidence, or allow you to predict and execute follow-up experiments, that will help discriminate between the life or nonlife hypotheses?
\end{itemize}
This framework, like others, is intended to improve the communication of uncertainty during the discovery process and to encourage transparency in the reporting of results. Although the \citet{meadows2022community} framework was developed with application to biosignatures, the same five questions can also be applied to technosignatures by interpreting Q3 as asking whether abiotic and human-made sources of the signal have been ruled out.

The five questions Q1--Q5 are useful for assessing whether a claim of life detection should be accepted, but the framework says much less about how a claim comes to be rejected. This omission is significant because most claims of life detection are never formally rejected. The canals of Mars are perhaps the clearest example of a claim that was eventually shown to be false, although this took about sixty years and required images from a spacecraft. Many more recent claims remain unresolved, with most scientists remaining skeptical while a smaller community continues to advocate for the claim. In such examples, no single observation has been able to settle the matter. Some of these claims may never be resolved because the object or event of interest is no longer available for further observation.

This paper discusses several historical and recent biosignature and technosignature detection claims using the standards of evidence framework developed by \cite{meadows2022community}. Previous studies have examined the problem of false positives and the difficulty of ruling out abiotic explanations that have yet to be conceived \citep[e.g.,][]{vickers2023confidence,smith2023life,foote2023false,arthur2025life}. In the case of exoplanets, \cite{seager2025prospects} argued that early JWST results require allowing ``parallel interpretations'' of spectra that may not be resolved until the next generation of observatories. \cite{stevenson2025k2} demonstrated a detailed application of the five questions to K2-18 b, while this paper applies the same questions to eleven claims made over more than a century in order to compare the results. The analysis is intended as a working example of how the five questions can be used, where they are informative, and how they might be improved.

The five questions are examined here from the perspective of falsification described by \cite{popper1959logic}, which holds that a scientific hypothesis must be open to refutation by experiment or observation. Section~\ref{sec:falsification} describes this perspective and shows how each of the five questions can be interpreted as an attempt at refutation. Section~\ref{sec:cases} applies the five questions to eleven claims, presented in chronological order. Section~\ref{sec:discussion} compares the outcomes of these claims and suggests several modifications to the five questions, and Section~\ref{sec:conclusion} concludes.

\section{Falsification and the Five Questions}
\label{sec:falsification}

The framing of this paper follows the view of science described by \cite{popper1959logic,popper1963conjectures}, in which a hypothesis is considered scientific to the extent that it can be refuted or \textit{falsified} by some possible experiment or observation. A hypothesis earns confidence in this view by surviving tests that could have refuted it, rather than by accumulating observations that agree with it. There is nothing wrong with proposing a bold hypothesis, as long as it can be tested and, in principle, falsified. The hypothesis that Mars was inhabited, for example, was a legitimate conjecture that was specific enough to be tested; however, Lowell's mistake was continuing to defend this hypothesis after the tests had falsified it.

Popper also noted an asymmetry between universal and existential statements that is particularly relevant for life detection. A \textit{universal statement}, such as ``all swans are white,'' can be refuted by a single observation of a black swan but can never be fully verified as true. By contrast, an \textit{existential statement}, such as ``there exists a black swan,'' would be demonstrated by a single observation of a black swan but could never be refuted by any number of unsuccessful searches finding only white swans. The general hypothesis that ``life exists beyond Earth'' is an existential statement, as are the hypotheses that ``some stars are surrounded by Dyson spheres'' and ``some interstellar objects are technological artifacts.'' Such general hypotheses are valuable for motivating searches, and null results can place upper limits on their prevalence \citep{haqq2012likelihood,wright2018much}, but they can never be refuted. A specific detection claim is different because it is bounded in space, time, and often magnitude (e.g., there are canals on the surface of Mars, there is phosphine at 20\,ppb in the clouds of Venus, or a particular star is surrounded by a Dyson sphere). A bounded claim makes falsifiable predictions, and is therefore testable. But refuting a bounded claim does not necessarily affect the general hypothesis: the absence of canals on Mars, for example, says nothing about whether Mars has ever hosted life.

Each of the five questions can be interpreted as asking whether a particular attempt at refutation has been made and survived:
\begin{itemize}
    \item Q1 tests the claim that the signal is real. This claim would be refuted if the signal disappears when the same data are examined with an independent analysis, or when a persistent source is observed again with another instrument. The failure of a transient signal to repeat does not refute this claim, although it may prevent the source from being identified under Q2.
    \item Q2 tests the claim that the signal has been attributed to the correct source. This claim would be refuted if another source can explain the same data equally well or better.
    \item Q3 asks whether abiotic sources have been ruled out. A ``yes'' to Q3 is an assertion that no abiotic process could produce the signal; this is a universal statement that can be refuted by identifying a single abiotic process but can never be verified as true. Any ``yes'' to Q3 is therefore provisional, as the list of abiotic processes under consideration is never known to be complete \citep{vickers2023confidence}.
    \item Q4 asks whether life is likely to produce the signal in the relevant environment. As currently phrased, this question asks for a probability estimate rather than describing a test. Q4 only becomes a test if the life hypothesis is specific enough to predict something else that can be checked.
    \item Q5 asks for independent lines of evidence, including follow-up experiments predicted by the hypothesis. This is the closest of the five questions to Popper's criterion, as it asks whether the life hypothesis has made a prediction that could have failed and whether that prediction held.
\end{itemize}

One qualification to this view is that a test almost never applies to a single hypothesis in isolation but also depends upon assumptions about calibration, data processing, and background models, so a negative result can always be attributed to one of these auxiliary assumptions instead of the claim itself \citep{kitcher1982abusing}. Popper recognized this possibility and warned that some ``genuinely testable theories, when found to be false, are still upheld by their admirers---for example by introducing \textit{ad hoc} some auxiliary assumption, or by re-interpreting the theory \textit{ad hoc} in such a way that it escapes refutation'' \citep[][p.~37]{popper1963conjectures}. Revising a claim in response to new data is a legitimate practice when the revised claim makes new predictions that are then tested \citep{lakatos1970falsification}, but it becomes a warning sign when each revision only accommodates the latest contrary result so that the claim is progressively reduced to fit the data.

A second qualification is that not every claim concerns something that can be observed again. \cite{cleland2002methodological} distinguished between experimental science, in which conditions can be repeated, and historical science, in which a past event must be inferred from the traces it left behind by searching for a ``smoking gun'' that discriminates among rival explanations. A radio signal that lasted 72 seconds in 1977, an object that passed through the Solar System in 2017, and the sky as it was photographed in the 1950s are all historical in this sense. \cite{dick2013discovery,dick2018astrobiology} likewise described discovery in astronomy as an extended process of detection, interpretation, and understanding, which can take decades and can stall at any stage.

\cite{cleland2019quest,cleland2019moving} has suggested that the search for life should focus on anomalies---phenomena that resist explanation by known abiotic processes---rather than on features defined in advance as signs of life \citep[see also][]{cleland2026anomalous}. Several of the claims examined below began in this way, but an anomaly is only the starting point for a hypothesis rather than a test of one. The five questions thus still apply to whatever hypothesis is offered as an explanation for an anomaly.

For each claim examined below, the five questions are followed by a discussion of what observation would refute the claim, whether this observation has been made, and whether it can still be made. This discussion is summarized in the final column of Figure~\ref{fig:standards} as one of three outcomes. A claim is \textit{refuted} if a test that could have gone either way went against it. A claim is \textit{testable} if the target or archive remains available and a decisive test can be performed. A claim is \textit{stranded} if no decisive test is possible at present, either because the target is gone or the event has not repeated, or because the event lies so far in the past that its surviving traces cannot distinguish between the possibilities. Testable and stranded claims both remain open.

\section{Case Studies}
\label{sec:cases}

\begin{figure}[!htbp]
    \centering
      \makebox[\textwidth]{\includegraphics[width=6.5in]{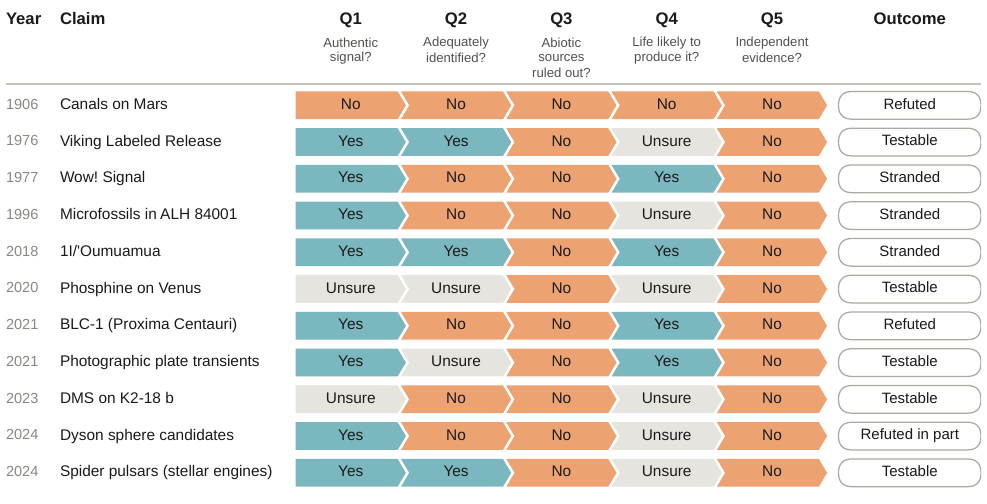}}
     \caption{Most claims of life detection remain unresolved. Eleven claims of life detection are evaluated using the framework developed by \cite{meadows2022community}. Q3--Q5 are assessed conditionally by presuming the preceding questions are yes/satisfied. The final column indicates the outcome of each claim as defined in Section~\ref{sec:falsification}.}
    \label{fig:standards}
\end{figure}

The following sections will examine several detection claims using these five criteria, assigning each a value of ``yes/satisfied,'' ``no/unsatisfied,'' or ``unsure.'' The results are summarized in Figure~\ref{fig:standards}. These assessments reflect present knowledge, rather than what was known at the time each claim was made. Q3 through Q5 are also assessed conditionally, by supposing that the preceding questions have been satisfied, which allows a claim with a contested signal to still be evaluated in terms of its interpretation.

\subsection{Canals on Mars}

\cite{lowell1906mars} mapped hundreds of the fine linear features on Mars that \cite{schiaparelli1878osservazioni} had described as \textit{canali} and claimed that they were irrigation canals constructed by an intelligent civilization. \cite{evans1903experiments} showed that observers tend to draw straight lines connecting irregular markings near the limit of resolution, and larger telescopes later resolved the lines into irregular patches. The Mariner 4 spacecraft returned images in 1965 that showed a cratered surface with no evidence of canals \citep[][see \citealt{dick1996biological} for a history]{leighton1965mariner}, so Q1 and Q2 are both unsatisfied. Q3 is also unsatisfied because natural explanations for linear markings were proposed at the time and the eventual explanation was not biological. Many astronomers in 1906 would likely have considered Q4 to be satisfied despite the objections of \cite{wallace1907mars}; however, present knowledge of the martian environment makes Q4 unsatisfied. Q5 is unsatisfied because the seasonal changes that Lowell cited as evidence of vegetation have since been explained without biology.

This refutation was possible because the claim was bounded, as it placed specific structures on a surface that could eventually be imaged at close range. Lowell's hypothesis was a reasonable conjecture, but Lowell attributed the failure of larger telescopes to reveal the canals to the limitations of those telescopes and their observers \citep{dick1996biological}, which is an example of what Popper described as re-interpreting a theory so that it escapes refutation.

\subsection{Viking Labeled Release}

The Labeled Release (LR) experiment on the two Viking landers added a nutrient solution labeled with $^{14}$C to samples of martian regolith and monitored the air above each sample for radioactive gas. \cite{levin1976viking} reported a prompt release of labeled gas at both landing sites but not from heat-sterilized controls, which met the criteria established before the mission for a positive biological response. The Viking science team concluded that the response was most likely chemical, as no organic molecules were found in the regolith \citep{klein1978viking}, although \cite{levin2016case} have continued to argue for a biological origin. Q1 and Q2 are satisfied because the release of labeled gas is not disputed. The detection of perchlorate by the Phoenix lander \citep{hecht2009detection} could explain the absence of organic molecules \citep{navarro2010reanalysis}, which removed the primary argument against a biological interpretation. But the products of perchlorate exposed to ionizing radiation can also account for the LR results \citep{quinn2013perchlorate}, so Q3 remains unsatisfied. Q4 remains unsure because it is uncertain whether organisms like the soil microbes on Earth that release carbon dioxide from simple nutrients could persist in the martian regolith. Q5 remains unsatisfied because the other Viking biology experiments did not provide consensus support. A reanalysis of the Pyrolytic Release experiment by \cite{spacek2026technical} argued that no demonstrated abiotic mechanism can reproduce all of its results, which could help satisfy Q5 if it holds up to further scrutiny.

The LR experiment was designed as a test, with criteria stated in advance and a control intended to distinguish biology from chemistry. These criteria were met, but the heat control could not exclude a chemical oxidant that is also destroyed by heat, which illustrates the problem of unconceived alternatives \citep{vickers2023confidence} and shows why meeting criteria set in advance cannot substitute for Q3. The biological hypothesis has thus not been refuted. The claim remains open and testable because the regolith remains available and an improved experiment can still be performed, such as a version of the LR experiment that separately provides left-handed and right-handed forms of the nutrients (which chemical processes should not distinguish) \citep{levin2016case}; however, no metabolic life detection experiment has been sent to Mars since 1976.

\subsection{Wow! Signal}

The ``Wow!'' signal was a strong narrowband radio signal detected in August 1977 by the Big Ear radio telescope during the Ohio State SETI survey \citep{dixon1985ohio,mendez2026ohio}. The signal was close to the 1420\,MHz hydrogen line that \cite{cocconi1959searching} had predicted for an interstellar beacon, and its rise and fall over 72 seconds matched the passage of a fixed point on the sky through the telescope beam. Q1 is satisfied because no terrestrial transmitter, satellite, or instrumental fault has been identified as the cause of the signal \citep{gray2001vla,mendez2025arecibo}. However, the source itself remains unknown and follow-up searches have never found the signal again \citep{gray2001vla,gray2002search,harp2020ata}, so Q2 remains unsatisfied. \cite{mendez2025arecibo,mendez2024arecibo} have suggested that the signal was a sudden brightening of a cold hydrogen cloud (e.g., triggered by a magnetar flare), so Q3 remains unsatisfied. A narrowband signal near the hydrogen line is the kind of signal that human technology produces and that \cite{cocconi1959searching} predicted for an extraterrestrial transmitter, so Q4 is satisfied if the preceding questions are also satisfied. Q5 remains unsatisfied in the absence of independent lines of evidence.

The technological hypothesis predicted that the signal would be detected again, which has not occurred in nearly fifty years of searching. However, a transmitter could be intermittent, and a claim that is not bounded in time cannot be refuted by any number of null results, so the claim is stranded. The proposal by \cite{mendez2024arecibo} is valuable because it is itself testable through the prediction that similar brightenings of hydrogen clouds should be observable. Such an observation would show that a natural process is sufficient to explain the Wow! signal, although the claim would still remain stranded rather than refuted.

\subsection{Microfossils in ALH 84001}

\cite{mckay1996search} claimed that the martian meteorite ALH 84001 contains evidence of past life, based on the association of carbonate globules, polycyclic aromatic hydrocarbons, grains of magnetite and iron sulfide that resemble those produced by some bacteria, and elongated structures that resemble microfossils. Q1 is satisfied because these features are present in a meteorite known to originate from Mars. But \cite{bradley1997no} argued that the elongated structures are the edges of mineral layers combined with artifacts of sample preparation, so Q2 remains unsatisfied. \cite{golden2001simple} produced similar carbonates, magnetite, and sulfides through a simple inorganic process, and \cite{steele2022organic} showed that the organic molecules formed through reactions between water and rock, so Q3 remains unsatisfied even though \cite{thomas2009origins} have maintained that some of the magnetite is consistent with a biological origin. Some bacteria on Earth produce similar magnetite, but the proposed microfossils are much smaller than any known free-living cells, so Q4 remains unsure. Q5 remains unsatisfied because each line of evidence has since been given a nonbiological explanation, and lines of evidence that are each ambiguous do not become independent support when they are combined.

The claim is stranded rather than refuted, as it concerns events that occurred about four billion years ago. The meteorite remains available for further analysis, but each demonstration of an abiotic process only shows that life is not needed to explain a particular feature. No analysis of the meteorite could show that life was absent.

\subsection{1I/'Oumuamua}

\cite{loeb2022possibility} has claimed that the interstellar object 1I/'Oumuamua may be a technological extraterrestrial artifact, such as a thin craft propelled by stellar radiation. This hypothesis was introduced after the observations had been made, in order to explain the acceleration of the object without visible outgassing \citep{micheli2018non,bialy2018could}. No study disputes the detection of 1I/'Oumuamua or its identification as an interstellar object, so Q1 and Q2 are satisfied and the discussion concerns the \textit{interpretation} of the data. \cite{bannister2019natural} argued that non-technological processes are sufficient to explain its properties, and \cite{jackson20211i} and \cite{desch20211i} suggested that it is a fragment of a Pluto-like exoplanet, which \cite{siraj2022mass} disputed on grounds of mass balance and \cite{desch2022some} defended. \cite{bergner2023acceleration} later showed that the release of molecular hydrogen trapped in water ice could account for the acceleration, so Q3 remains unsatisfied. Human-made objects can show the same behavior, as the rocket booster 2020 SO from a 1966 mission to the Moon has thin walls and a large area for its mass, and was found to be pushed away from the Sun without a cometary tail \citep{loeb2022possibility}. Q4 is therefore satisfied once the preceding questions are supposed to be satisfied. The disagreement instead concerns the \textit{prior odds} of extraterrestrial technology in the Solar System \citep{haqq2012likelihood}, which \cite{loeb2022possibility} placed much higher than most others (see Section~\ref{sec:bayes}). Radio searches found no narrowband signals from 1I/'Oumuamua \citep{enriquez2018breakthrough,tingay2018serendipitous,harp2019radio}, and no other independent line of evidence exists to satisfy Q5.

The departure of 1I/'Oumuamua from the Solar System leaves this claim stranded, as a natural explanation is sufficient but no observation could now decide between the possibilities. A similar claim has since been raised for 3I/ATLAS \citep{hibberd2025interstellar}, which is a specific claim that can be tested on its own. The general hypothesis that some interstellar objects are technological artifacts can never be refuted, because showing that one interstellar object is natural does not rule out the possibility that another is technological.

\subsection{Venus}

\cite{greaves2021phosphine} have claimed that JCMT and ALMA observations indicate the presence of phosphine (PH$_3$) in the atmosphere of Venus, which the authors argue has no known abiotic source there. The initial abundance of up to 20\,ppb was later revised to $\sim$1\,ppb \citep{greaves2021reply}. \cite{villanueva2021no} attributed the JCMT features to SO$_2$, and \cite{cordiner2022phosphine} found no PH$_3$ in SOFIA observations. \cite{greaves2021reply,greaves2023comment} have disputed the attribution to SO$_2$ and suggested that time-variable destruction of PH$_3$ by sunlight could explain the SOFIA result, and a long-term JCMT monitoring program has since recovered the PH$_3$ line again \citep{clements2024venus}. A reanalysis of mass spectrometer data from the 1978 Pioneer Venus probe also identified PH$_3$ as one of several trace species in the clouds \citep{mogul2021venus}. These results remain in conflict with the reported non-detections, so Q1 and Q2 remain unsure. \cite{bains2021phosphine} argued that no known abiotic mechanism could produce this abundance, but volcanic sources \citep{truong2021volcanically} and the corrosion of large impactors \citep{omran2021phosphine} have been suggested, so Q3 remains unsatisfied. Production of PH$_3$ on Earth is associated with anaerobic ecosystems \citep{sousa2020phosphine}; however, PH$_3$ also occurs on Jupiter and Saturn without being considered a biosignature, so Q4 remains unsure. Independent lines of evidence for a biological origin do not yet exist, which means that Q5 remains unsatisfied, although the Venus Life Finder mission is awaiting launch and is intended to make in situ measurements that could provide such evidence \citep{seager2022venus}.

The PH$_3$ claim remains open and testable, as Venus can be observed again and the claim is bounded by abundance and altitude. The initial abundance was revised downward and a non-detection has been attributed to temporal variation, which is legitimate if the revised claim leads to new predictions that are then tested. Destruction by sunlight predicts that PH$_3$ should be more readily detected as the observed part of the atmosphere moves from night into day than as it moves from day into night, and \cite{clements2024venus} noted that the existing detections and upper limits may follow this pattern. This result remains tentative, and the same variation would be expected for PH$_3$ from an abiotic source, so it would support the presence of PH$_3$ rather than a connection to life. The Pioneer Venus reanalysis provides some support from an independent group and instrument. A preliminary analysis of the JCMT monitoring data also suggests a broadly consistent abundance of about 0.3\,ppm at an altitude near 55\,km \citep{clements2024venus}; however, the spectral line itself has yet to be detected by a group independent of the original team. A sufficiently sensitive in situ measurement that found no PH$_3$ would refute the claim.

\subsection{BLC-1}

Breakthrough Listen Candidate 1 (BLC-1) was a narrowband radio signal near 982\,MHz detected in 2019 in observations of Proxima Centauri with the Parkes radio telescope \citep{smith2021radio}. The signal persisted for several hours and appeared only when the telescope was pointed toward the star, which allowed it to pass all of the filters used to reject radio-frequency interference. However, \cite{sheikh2021analysis} found dozens of similar signals at frequencies related to common clock oscillators, some of which appeared when the telescope was pointed away from the star, and concluded that BLC-1 was an intermodulation product of local interference. The signal is present in the data, which makes Q1 satisfied, while its attribution to human technology makes Q2 and Q3 unsatisfied. As with the Wow! signal, a narrowband radio signal is the kind of signal that human technology produces, and \cite{sheikh2021analysis} found that the drift of BLC-1 was consistent with a transmitter in the Proxima Centauri system, so Q4 is satisfied. Q5 remains unsatisfied because the signal was not detected again.

BLC-1 is the clearest example in Figure~\ref{fig:standards} of refutation as a deliberate practice. BLC-1 itself passed the test of alternating pointings, but the off-target pointings showed that the related signals were local interference, and the frequency of BLC-1 differed from several of these signals by exact multiples of a common clock oscillator frequency. The interpretation as intermodulation also predicted strong interfering signals at three specific frequencies, and such signals were found at two of them. The team that found the candidate thus designed and applied these tests and published the candidate along with its refutation, without ever claiming a detection. The assessments for BLC-1 are identical to those for the Wow! signal, and the difference in outcome arises because the observations of BLC-1 spanned a wide bandwidth with alternating pointings on and off the target, which provided a population of related signals against which BLC-1 could be tested.

\subsection{Photographic Plates}

\cite{villarroel2021exploring,villarroel2025aligned} have identified transient optical events in pre-Sputnik-era plates from the Palomar Sky Surveys, which the authors suggest would be consistent with glint from highly reflective objects near geosynchronous orbit \citep{villarroel2022glint}, and \cite{bruehl2025transients} argued that these events are correlated with nuclear tests and reports of unidentified anomalous phenomena. The properties of these transient events (referred to as ``transients'') remain contested, as the digitized plates could contain artifacts from scanning, and \cite{hambly2024nature} argued that the transients reported by \cite{villarroel2021exploring} are likely to be emulsion defects that may have been introduced during plate-to-plate copying. \cite{villarroel2025image} responded that the sharp and round image profiles are also what would be expected from flashes lasting less than a second, and \cite{busko2026fast} argued that the transients show the optical aberrations expected for light that has passed through the telescope. \cite{villarroel2025aligned} also reported a deficit of transients within Earth's shadow, which the authors interpret as evidence of physical orbiting objects. \cite{doherty2026independent} reproduced this deficit by applying separately written code to the same catalog, and \cite{bruehl2026machine} found that the deficit is largest among the transients that a machine learning model rated as most likely to be real. However, \cite{watters2026critical} have argued that the deficit is not robust against a more realistic null hypothesis for plate defects, and \cite{villarroel2026response} have disagreed. Independent analyses have since reported similar transients on plates from the Hamburg Observatory \citep{busko2026searching} and recovered about two thirds of the catalog of \cite{solano2022discovering} without a significant association with nuclear tests \citep{hayes2026independent}. The transients are therefore present in the plate data regardless of who examines them, which makes Q1 satisfied. Whether they are images of objects in the sky or defects in the plates is a question of identification. \cite{yang2026microscopy} examined the original glass plate for one event and a copy plate for another and found that the transients are present on both, but the authors concluded that microscopy of individual sources cannot distinguish a brief flash from an emulsion defect, so Q2 remains unsure.

Abiotic sources were initially considered unlikely \citep{villarroel2022glint}, but \cite{cann2026storm} has proposed that charged micrometeoroid dust trapped near geosynchronous orbit during geomagnetic storms could aggregate into reflective icy bodies a few meters across. This mechanism is speculative and untested, and \cite{villarroel2026modelling} argued that the particles in a dusty plasma are too small to match the inferred sizes of the reflecting surfaces and that a population of metallic asteroid fragments is also implausible; however, the possibility of an abiotic explanation means that Q3 is unsatisfied. The hypothesis that highly reflective extraterrestrial spacecraft visited Earth in the recent past is consistent with what is known about life on Earth because humans already launch such spacecraft, which makes Q4 satisfied. Correlations with nuclear tests or anomalous sightings are not independent data, and an ideal independent line of evidence would instead be plates taken at another observatory at the same time. The Hamburg analysis is a first step in this direction, but Q5 remains unsatisfied for now.

The photographic plate claim concerns the sky of seventy years ago, but it remains open and testable because the plates still exist and can be examined further. If the transients are sunlight reflected from objects in orbit, then they should be less common within Earth's shadow. This prediction could have failed, but \cite{villarroel2025aligned} reported that it held, so the dispute is over whether the test itself was sound. Repeating the test with plates from other observatories would help to resolve this dispute, and a result that showed no deficit within Earth's shadow would count against the claim. Project Lost Light\footnote{\url{https://lostlightproject.netlify.app}} now offers awards for analyses of other pre-Sputnik plate collections. Each team is required to register its sample and methods in advance, and null and refuting results are equally eligible. A stronger test would be to find the same transient on plates exposed at the same time at two observatories, which would establish that the event was real and provide a distance through parallax. No such plates of comparable depth are available for the two events examined by \cite{yang2026microscopy}, but other collections may contain them for other events.

\subsection{K2-18 b}

\cite{madhusudhan2023carbon,madhusudhan2025new} have claimed that JWST transmission spectra of the sub-Neptune K2-18 b indicate the presence of dimethyl sulfide (DMS) and dimethyl disulfide (DMDS), which the authors interpret as a possible biosignature. \cite{stevenson2025k2} applied the five questions to this claim and found that the follow-up MIRI observations ($\sim$6--12\,$\mu$m) are affected by instrumental systematics and depend on the choice of wavelength binning, so the MIRI observations do not satisfy Q1. The earlier NIRISS and NIRSpec observations (0.9--5.2\,$\mu$m) remain valid and confirm the presence of CH$_4$, but the evidence for DMS and DMDS in all of the JWST data remains of low confidence, and joint analyses of the three instruments have found no statistically significant evidence for either molecule \citep{luque2025insufficient,stevenson2025k2}. Q1 is therefore unsure, as the spectrum of the planet is authentic but the signal attributed to DMS has not been shown to be statistically significant. Several retrieval analyses have shown that the features attributed to DMS and DMDS are also consistent with other molecules that would not be compelling as biosignatures \citep[e.g.,][]{luque2025insufficient,stevenson2025k2,welbanks2026challenges}. \cite{pica2026systematic} searched for 661 molecules and found that DMS was the only one with a consistent, if modest, preference across the datasets; however, these authors and \cite{binet2026homogeneous} both note that more observations are needed to identify the specific molecules, so Q2 remains unsatisfied. Abiotic pathways for forming trace amounts of DMS in massive H$_2$ atmospheres \citep{hu2025water} likewise leave Q3 unsatisfied. DMS on Earth is produced primarily by marine microbes \citep{schwieterman2018exoplanet}, but biogenic sulfur production would need to be at least about 20 times greater than on Earth for DMS to accumulate to detectable levels on K2-18 b \citep{tsai2024biogenic}, so Q4 remains unsure. Q5 remains unsatisfied because the MIRI data do not provide a meaningful independent source of information \citep{stevenson2025k2}.

The K2-18 b claim consists of two parts that differ in their testability. The presence of DMS at a stated abundance is a bounded claim about a planet that can be observed again, and enough additional transits could confirm or refute it, which makes this part of the claim open and testable. \cite{madhusudhan2023carbon} stated in advance that mid-infrared observations could confirm the presence of DMS through a strong spectral feature expected near 7\,$\mu$m. \cite{madhusudhan2025new} reported that the MIRI observations provide such evidence for DMS or DMDS, but other analyses of the same data have not supported this result \citep{luque2025insufficient,stevenson2025k2}. The claim that DMS on K2-18 b must be produced by life is not testable at present, as abiotic pathways would remain possible even if DMS were confirmed, which is consistent with the suggestion by \cite{seager2025prospects} that the ``parallel interpretations'' allowed by JWST spectra may not be resolved until the next generation of observatories.

\subsection{Dyson Sphere Candidates}

\cite{dyson1960search} suggested that a civilization that enclosed its star in order to harvest its energy would be detectable through excess infrared radiation. As part of Project Hephaistos, \cite{suazo2024project} searched about five million stars in the Gaia, 2MASS, and WISE catalogs and identified seven M dwarfs (candidates A through G) with mid-infrared excesses consistent with partial Dyson spheres, while noting that abiotic explanations remained possible and describing the follow-up observations needed to test them. Q1 is satisfied because the excess flux is real. However, the excess for most candidates has since been shown or is suspected to come from a background source, which makes Q2 and Q3 unsatisfied. A partial Dyson sphere with an adjustable covering fraction and temperature can fit a wide range of spectra, and no existing technology operates at the scale of a star, so Q4 remains unsure. Independent lines of evidence for any of the candidates do not exist, so Q5 remains unsatisfied.

Each candidate is a bounded claim that the excess infrared radiation comes from the star itself, so the claim would be refuted if observations at higher resolution showed that the excess comes from a separate source. This has now occurred for at least three of the seven candidates. Radio observations attributed the excess of candidate G to a background galaxy \citep{ren2024background,ren2025high}, and JWST observations did the same for candidates D and E \citep{zackrisson2026project}. Archival data also show evidence of contamination for candidates B and C, although further observations are needed to confirm this \citep{ren2026archival}. Members of the team that proposed the candidates participated in these tests \citep{korn2026project,zackrisson2026project}. Candidates D and E showed no obvious signs of contamination in the archival data, and the background galaxies were only revealed by JWST, which suggests that an anomaly may appear to have no known explanation simply because the available data lack sufficient resolution. The general hypothesis that some stars are surrounded by Dyson spheres remains unaffected, as these results can only place tighter limits on how common Dyson spheres might be.

\subsection{Spider Pulsars}

\cite{vidal2016stellivore} has suggested that some binary stars might be living organisms or technological systems, referred to as ``stellivores,'' with one star feeding on another through accretion. This idea extrapolates the Kardashev scale \citep{Kardashev1964} to a civilization whose growing energy consumption may eventually require it to harvest the mass of its host star \citep{haqq2025projections}. Such a stellivore might be identified through anomalously high energy rate densities \citep{vidal2019energy} or by its use of the host star as a ``stellar engine'' to travel toward new stars. \cite{vidal2024spider} developed a model of such an engine and claimed that spider pulsars (millisecond pulsars ablating a low-mass companion) are candidate examples. These systems evaporate the companion star instead of accreting from it, which this model interprets as a stellivore using its companion as propellant to travel toward another star. \cite{vidal_2026_20286976} later identified up to seven spider pulsar systems with properties consistent with such an engine. The signal in this case is the spider pulsar systems themselves, with the evaporation of the companion star and the velocities of these systems offered as the evidence for a stellar engine, while motion toward nearby stars is an attempt to find additional evidence. Q1 is satisfied because these are known stellar systems, and Q2 is satisfied because their identification as compact binaries is not disputed. \cite{vidal2024spider,vidal_2026_20286976} noted the conventional astrophysical interpretations for the properties of these systems, so Q3 remains unsatisfied. Q4 depends on whether a society could sustain exponential growth to the point of harvesting stellar mass \citep{haqq2025projections} and steering a binary system toward another star, which is far beyond any existing technology, and thus remains unsure. \cite{vidal2024spider} used Gaia data to look for close encounters between candidates and nearby stars as an independent line of evidence, as goal-directed motion toward nearby stars would be a property of these systems that would be difficult to explain with conventional astrophysics. However, the stars may only overlap from our vantage given the uncertainties in their distances, and such motion could be coincidental unless population studies show otherwise, so Q5 remains unsatisfied.

The spider pulsar claim remains open and testable, as the proposed stellar engines make predictions that could be checked with further observations. \cite{vidal2024spider} identified a possible target star for the spider pulsar PSR J1959+2048 and predicted that the system will eventually slow down to match the motion of this star, which could be tested by repeating precise measurements of its motion. Improved distance measurements that showed no close encounter between the two would refute the claim for this particular system. \cite{vidal2024spider} also predicted that large changes in these systems should originate from the pulsar rather than its companion star, and \cite{vidal_2026_20286976} reported that recent gamma-ray observations \citep{satybaldiev2026gamma} are consistent with this prediction, although the same observations may also have a conventional astrophysical interpretation. However, technology is a flexible explanation, and a hypothesis that could accommodate any behavior of a binary system would not be testable. For example, \cite{vidal2024spider} also suggested that a stellar engine might not always travel toward a nearby star, which would allow the general hypothesis to survive even if no such encounters were found. The stellar engine hypothesis is therefore most useful when it states what such an engine would \textit{not} do, such as the prediction by \cite{vidal_2026_20286976} that the fraction of gamma-ray emission that varies over each orbit should not exceed about 50\%.

\section{Discussion}
\label{sec:discussion}

The purpose of this exercise has been to demonstrate the application of the standards of evidence framework to eleven claims of life detection. The preceding sections have characterized each claim according to whether it is refuted, stranded, or testable, with Q1--Q5 answered for each claim. However, the original five questions contain some ambiguity or subjectivity in their phrasing, which limits their utility in resolving life detection claims. This section examines what can be learned by comparing the assessments and outcomes of the eleven claims, with suggestions for a revised set of questions based on the extent to which a life detection claim can be falsified.

\subsection{Patterns Among the Claims}
\label{sec:patterns}

Several patterns emerge from the comparison of these eleven claims in Figure~\ref{fig:standards}:

\begin{enumerate}
    \item \textit{Unmet Standards} -- None of the eleven claims satisfies Q3 or Q5. No claim has ruled out abiotic sources, and no claim is supported by an independent line of evidence.
    \item \textit{Undisputed Data} -- 1I/'Oumuamua, the Viking LR experiment, and the spider pulsars are the only cases where both Q1 and Q2 are satisfied, which means there is no disagreement about the data themselves. The discussion about each claim being a biosignature or a technosignature is based on Q3 and different interpretations, or subjective prior odds, of the same data. 
    \item \textit{Human Resemblance} -- Q4 is satisfied for the Wow! signal, 1I/'Oumuamua, BLC-1, and the photographic plates because each signal resembles something that human technology already produces, in the same way that O$_2$ and CH$_4$ together in the spectrum of an exoplanet would satisfy Q4 because life on Earth produces this combination. Lowell's canals of Mars might have received the same assessment in 1906, but present knowledge of the martian environment makes Q4 unsatisfied. Q4 remains unsure for all of the biosignature claims of Figure~\ref{fig:standards} because it is uncertain whether life could produce these signals in the environments where they were reported. Q4 is also unsure for the Dyson sphere candidates and the spider pulsars, as these would require technology on a scale far beyond that of humans.
    \item \textit{Early Refutation} -- All three refutations occurred at Q1 or Q2: the canals were not real, BLC-1 was caused by local interference, and the infrared excess of the refuted Dyson sphere candidates originated from background galaxies. The life hypothesis itself was not tested in any of these cases, and the signal was instead shown to be something other than what it was claimed to be. It is also worth noting that BLC-1 and the Dyson sphere candidates were presented by their discoverers as candidates rather than as detections, so the canals of Mars remain the only example of a confident claim of life detection that has been conclusively refuted.
    \item \textit{Lasting Uncertainty} -- In cases where the signal satisfied Q1 and Q2, the focus has moved to Q3 and Q4 and remained there. This is a consequence of the form of these questions, as a ``yes'' to Q3 is a universal statement that cannot be verified and Q4 asks for a judgment of probability. A life hypothesis can be made unnecessary at these steps by showing that an abiotic process is sufficient, but the life hypothesis cannot be refuted by Q3 or Q4. Any claim that passes Q1 and Q2 and for which an abiotic explanation is found may therefore be expected to remain open, whether or not it can still be tested.
    \item \textit{Divergent Outcomes} -- The assessments of Q1--Q5 do not predict the outcome of a claim. Six of the eleven cases shown in Figure~\ref{fig:standards} form three pairs with identical assessments. The Wow! signal and BLC-1 are the same kind of signal with identical assessments, but they have experienced different outcomes, as the first claim is stranded and the second has been refuted. ALH 84001 and the Dyson sphere candidates likewise share the same assessments, but the first claim is stranded while the second has been refuted in part. Only the Viking LR experiment and the spider pulsars share both their assessments and their outcome, as both remain open and testable.
\end{enumerate}

The claims that have been resolved appear to be distinguished from those that have not by factors that are not captured by the five questions. One such factor is access to the target (i.e., whether the target still exists and can be observed again with a better instrument). Another factor is whether the claim is bounded, so that it specifies what experiment or observation would falsify the claim. The resolution of a claim also depends upon whether the data were collected in a way that permits a test, as with the wide bandwidth and alternating pointings of the BLC-1 observations. The heat-sterilized controls used for the Viking LR experiment served a similar purpose, but these controls could not exclude a chemical oxidant and the claim remains unresolved.

\subsection{Improving the Five Questions}
\label{sec:improving}

The assessments of these eleven claims suggest that Q1 and Q2 can be used as originally worded, while Q3 and Q5 could be improved and Q4 could be replaced by a question about what would refute the claim. The complete set of revised questions is listed below, with a prime symbol used to distinguish Q3$'$, Q4$'$, and Q5$'$ from the original questions of the same number:

\begin{itemize}
    \item Q1 (\textit{Authentic Signal}): Have you detected an authentic signal?
    \item Q2 (\textit{Adequate Identification}): Have you adequately identified the signal?
    \item Q3$'$ (\textit{Known Alternatives}): Which abiotic sources have been proposed, and has each been tested and excluded?
    \item Q4$'$ (\textit{Refuting Test}): What experiment or observation would lead you to withdraw the claim, and can that test be performed?
    \item Q5$'$ (\textit{Falsifiable Prediction}): Has the life hypothesis made a prediction that could have failed, and did the prediction hold?
\end{itemize}

Q1 and Q2 are unchanged from \cite{meadows2022community}, as these questions were sufficient to identify all three of the refutations. The original Q3 asks whether abiotic sources have been ruled out, which can only ever be answered ``yes'' provisionally. Q3$'$ instead makes the list of alternatives explicit and indicates what work remains to be done.

The original Q4 asks whether life is likely to produce the signal, which is difficult to answer and was deemed ``unsure'' for six of the eleven claims. The four claims that satisfy the original Q4 are all technosignatures that resemble existing human technology, so this question in practice measures how closely a signal resembles what life or technology on Earth already produces, rather than the probability that life produced it. A discovery of life could instead begin with an anomaly that no theory had predicted \citep{cleland2019quest,cleland2019moving}, so a claim should not be weakened because the signal is unfamiliar or because the life hypothesis was introduced after the observation. The new Q4$'$ therefore replaces the original Q4 with a question that asks those making a claim to state at the outset what would refute it. Several of the cases examined in this paper already illustrate this practice, as the Viking LR experiment defined its control in advance, the BLC-1 team published its validation tests along with the candidate, and Project Hephaistos described the observations needed to test its candidates and helped to carry them out.

The original Q5 counts both the accumulation of more data of the same kind and the successful test of a new prediction as independent evidence. Popper argued that confirmations ``should count only if they are the result of \textit{risky predictions}'' \citep[][p.~36]{popper1963conjectures}, so Q5$'$ asks only about predictions that could have failed. Q5$'$ follows from Q4$'$, as a prediction can only be risky if some observation would refute the claim.

\begin{figure}[!htbp]
    \centering
      \makebox[\textwidth]{\includegraphics[width=6.5in]{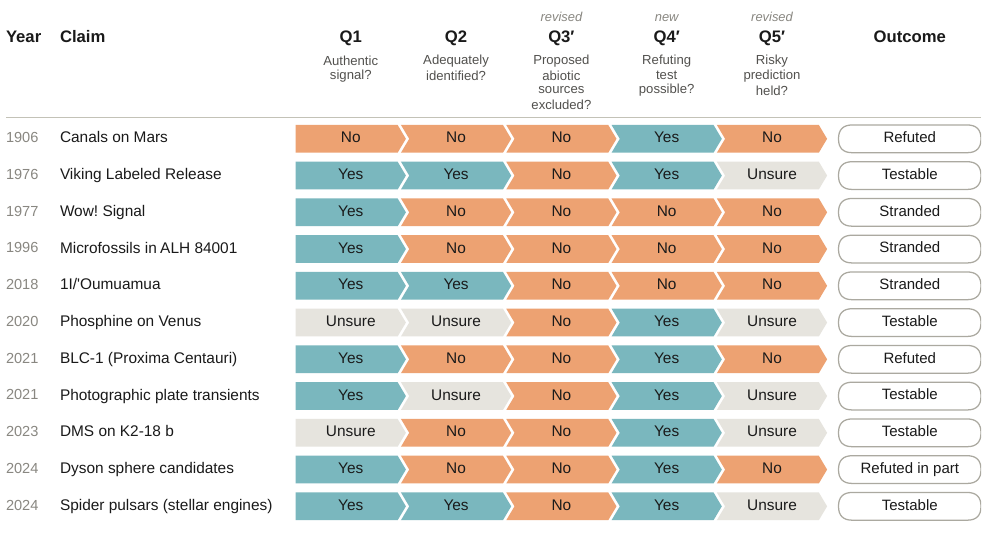}}
     \caption{The same eleven claims as in Figure~\ref{fig:standards} are evaluated using the revised questions suggested in Section~\ref{sec:improving}, with Q1 and Q2 unchanged, Q3$'$ and Q5$'$ rephrased, and Q4 replaced by Q4$'$.}
    \label{fig:revised}
\end{figure}

Figure~\ref{fig:revised} applies these revised questions to the same eleven claims, with Q1 and Q2 unchanged and their assessments carried over from Figure~\ref{fig:standards}. Q3$'$ is assessed as ``yes'' only if every abiotic source that has been proposed has also been tested and excluded. Q4$'$ is assessed as ``yes'' if an observation that would refute the claim can be described and could still be made. Q5$'$ is assessed as ``yes'' if the life hypothesis has made a risky prediction that was tested and held; ``unsure'' if such a prediction was reported to hold but remains contested, or if an abiotic alternative predicts the same result; and ``no'' if no such prediction has yet been tested, or if the prediction failed.

The assessments in Figure~\ref{fig:revised} differ from those in Figure~\ref{fig:standards} in several ways. Q3$'$ remains unsatisfied for every claim, but the revised wording requires each proposed abiotic source to be named and tested; for example, this makes clear that the assessment of the photographic plate case depends on abiotic proposals that remain speculative but have not been conclusively excluded, such as reflective ice formed from trapped dust \citep{cann2026storm} or fragments of metallic asteroids \citep{villarroel2026modelling}. The most important difference is that Q4$'$ separates the stranded claims from those that remain testable, so that the Wow! signal and BLC-1 no longer have identical assessments. Three pairs of claims still have identical assessments in Figure~\ref{fig:revised}, but each pair also shares the same outcome, as the Viking LR experiment and the spider pulsars are both testable, the Wow! signal and ALH 84001 are both stranded, and BLC-1 and the Dyson sphere candidates have both been refuted at least in part. The combination of Q4$'$ and Q5$'$ also corresponds to the outcome of all eleven claims, as the stranded claims satisfy neither question, the claims refuted in whole or in part satisfy Q4$'$ but not Q5$'$, and the testable claims satisfy Q4$'$ but remain unsure for Q5$'$. 

These modifications to the five questions are intended to advance the utility of the standards of evidence framework for characterizing claims of life detection. The modifications are also intended to provide guidance and best practices for those making life detection claims, such as by identifying possible tests and predictions that would falsify the claim. Answering all five revised questions as ``yes'' for a claim would still not provide absolute verification that life had been detected; nevertheless, a claim able to satisfy all of these questions would represent the most compelling evidence of extraterrestrial life ever discovered.

\subsection{The Fate of Unresolved Claims}
\label{sec:unresolved}

Most of the claims in Figure~\ref{fig:standards} remain unresolved, and some may never be resolved. This is an uncomfortable conclusion from the perspective of falsification, but it follows directly from the kinds of claims being made. The general hypotheses are existential and thus cannot be refuted, while several of the specific claims concern events that will never repeat. The claims that satisfy Q1 and Q2 also arrive at questions where the life hypothesis can be made unnecessary but cannot be refuted.

A few considerations may help in the treatment of claims that cannot be resolved. A claim that has not been refuted has not thereby earned any support or confidence in its validity, as a claim in Popper's view only gains confidence by surviving a test that could have refuted it. None of the eleven claims examined here has passed such a test to the satisfaction of both its proponents and its critics. The statement that a hypothesis ``has not been ruled out'' is not particularly useful, as the same statement can be applied to many hypotheses that nobody holds. A stranded claim can also still be reported accurately, such as by describing the Wow! signal as an unidentified radio signal that never repeated; this is a fair description that differs considerably from describing the signal as evidence of extraterrestrial technology. Life detection claims could likewise use qualifiers such as ``candidate'' or ``anomaly,'' in the sense described by \cite{cleland2019quest}, while also indicating for each candidate whether a test is possible. A catalog of unexplained observations can be valuable as a source of new hypotheses, provided that being unexplained is not mistaken for being explained by life.

\subsection{Bayesian Reasoning and Subjective Priors}
\label{sec:bayes}

Many people do not evaluate claims of life detection by asking whether they have survived a test. Bayes' theorem describes the practice of holding a degree of belief in a claim and updating it as new evidence arrives. In a Bayesian framework for biosignatures \citep{catling2018exoplanet} or technosignatures \citep{lingam2023technosignatures}, the probability of life given the data depends upon how likely the data would be with and without life, as well as upon the prior probability of life before the data were collected. The difficulty is that the prior is subjective, so different people assign very different priors to each of the outstanding claims. The data from 1I/'Oumuamua are not disputed, for example, but its proponents and critics hold very different prior odds of extraterrestrial technology in the Solar System \citep{haqq2012likelihood}. The likelihood of the data if life is present is also uncertain because it requires a model of what life would produce in a given environment (i.e., the question posed by the original Q4). \cite{spiegel2012bayesian} showed that the inference drawn from the early emergence of life on Earth depends strongly upon the choice of prior, and the same is likely true for most of the claims examined here.

People with different priors can still reach similar conclusions, but only if new evidence is much more likely under one hypothesis than under the alternatives. A risky prediction can provide this kind of evidence, because the predicted observation would be unlikely if the hypothesis were false. The strongest case is a refutation in Popper's sense, as an observation that would be impossible if the hypothesis were true gives even its proponents a reason to reject it. Such evidence is not available for a stranded claim at present, and disagreement over stranded claims will continue to reflect the subjective priors of those involved rather than the evidence.

\section{Conclusion}
\label{sec:conclusion}

This paper has applied the standards of evidence framework developed by \cite{meadows2022community} to eleven claims of life detection and has considered what observation would refute each claim. The five questions are useful for identifying where a claim is weak, as none of the eleven claims has ruled out abiotic sources (Q3) or been supported by independent lines of evidence (Q5), and only three of the claims involve data that are not in dispute (Q1 and Q2). But the original five questions do not indicate whether a claim has been, or can be, resolved. The canals of Mars, BLC-1, and several Dyson sphere candidates were refuted because the signal was inauthentic or misidentified, while the three claims with undisputed data have all remained open. Claims with identical assessments under the original five questions have also experienced different outcomes, which depend upon whether the target can be observed again and whether the claim is specific enough to be refuted.

The revised questions suggested in this paper provide a falsification-based framework for characterizing life detection claims and identifying the necessary tests to resolve them. Q3$'$ asks which abiotic sources have been proposed and tested, which indicates the work that remains to be done. Q4$'$ replaces the question of whether life is likely to produce the signal with a question about what observation would refute the claim, so that a signal is not judged by its resemblance to life or technology on Earth. Q5$'$ asks whether the life hypothesis has made a prediction that could have failed. The combination of Q4$'$ and Q5$'$ corresponds to whether each of the eleven claims has been refuted, remains testable, or is stranded (Figure~\ref{fig:revised}). This revised framework can be used for any contemporary or future life detection claim as a tool for assessing the claim and planning follow-up tests.

The canals of Mars remain the only confident claim of life detection to be conclusively refuted, and many of the other claims are likely to remain open for the foreseeable future. Disagreement over stranded claims in particular will continue to reflect subjective priors more than evidence. The default status for any claim of life detection should therefore be ``open'' in the absence of a decisive test, which is neither an acceptance nor a rejection of the claim. Future telescopes and missions may provide many more candidate biosignatures and technosignatures, and stating in advance what observation would refute each claim can improve the prospects for eventually finding life.

\section*{Acknowledgments}
This article was inspired by the session on ``Searching for Technological Signatures of Life Beyond Earth'' and other conversations at the 2026 Astrobiology Science Conference in Madison, Wisconsin. Thanks to Clément Vidal and Ravi Kopparapu for helpful conversations. This material is based upon work performed as part of the CHAMPs (Consortium on Habitability and Atmospheres of M-dwarf Planets) team, supported by the National Aeronautics and Space Administration (NASA) under Grant No. 80NSSC23K1399 issued through the Interdisciplinary Consortia for Astrobiology Research (ICAR) program. The author used Claude (Anthropic), a generative AI tool, to assist with drafting, editing, and checking portions of this manuscript. Any opinions, findings, and conclusions or recommendations expressed in this material are those of the author and do not necessarily reflect the views of any employer or agency.

\bibliographystyle{mnras}
\bibliography{main}

\begin{thebibliography}{}
\makeatletter
\relax
\def\mn@urlcharsother{\let\do\@makeother \do\$\do\&\do\#\do\^\do\_\do\%\do\~}
\def\mn@doi{\begingroup\mn@urlcharsother \@ifnextchar [ {\mn@doi@}
  {\mn@doi@[]}}
\def\mn@doi@[#1]#2{\def\@tempa{#1}\ifx\@tempa\@empty \href
  {http://dx.doi.org/#2} {doi:#2}\else \href {http://dx.doi.org/#2} {#1}\fi
  \endgroup}
\def\mn@eprint#1#2{\mn@eprint@#1:#2::\@nil}
\def\mn@eprint@arXiv#1{\href {http://arxiv.org/abs/#1} {{\tt arXiv:#1}}}
\def\mn@eprint@dblp#1{\href {http://dblp.uni-trier.de/rec/bibtex/#1.xml}
  {dblp:#1}}
\def\mn@eprint@#1:#2:#3:#4\@nil{\def\@tempa {#1}\def\@tempb {#2}\def\@tempc
  {#3}\ifx \@tempc \@empty \let \@tempc \@tempb \let \@tempb \@tempa \fi \ifx
  \@tempb \@empty \def\@tempb {arXiv}\fi \@ifundefined
  {mn@eprint@\@tempb}{\@tempb:\@tempc}{\expandafter \expandafter \csname
  mn@eprint@\@tempb\endcsname \expandafter{\@tempc}}}

\bibitem[\protect\citeauthoryear{Arthur, Nicholson  \& Mayne}{Arthur
  et~al.}{2025}]{arthur2025life}
Arthur R.,  Nicholson A.~E.,   Mayne N.~J.,  2025, \mn@doi [Monthly Notices of
  the Royal Astronomical Society] {10.1093/mnras/staf1204}, 541, 3664

\bibitem[\protect\citeauthoryear{Bains et~al.,}{Bains
  et~al.}{2021}]{bains2021phosphine}
Bains W.,  et~al., 2021, Astrobiology, 21, 1277

\bibitem[\protect\citeauthoryear{Bannister et~al.,}{Bannister
  et~al.}{2019}]{bannister2019natural}
Bannister M.~T.,  et~al., 2019, Nature Astronomy, 3, 594

\bibitem[\protect\citeauthoryear{Bergner \& Seligman}{Bergner \&
  Seligman}{2023}]{bergner2023acceleration}
Bergner J.~B.,  Seligman D.~Z.,  2023, \mn@doi [Nature]
  {10.1038/s41586-022-05687-w}, 615, 610

\bibitem[\protect\citeauthoryear{Bialy \& Loeb}{Bialy \&
  Loeb}{2018}]{bialy2018could}
Bialy S.,  Loeb A.,  2018, \mn@doi [The Astrophysical Journal Letters]
  {10.3847/2041-8213/aaeda8}, 868, L1

\bibitem[\protect\citeauthoryear{Binet, Madhusudhan, Holmberg  \& Sarkar}{Binet
  et~al.}{2026}]{binet2026homogeneous}
Binet M.,  Madhusudhan N.,  Holmberg M.,   Sarkar S.,  2026, \mn@doi [The
  Astrophysical Journal Letters] {10.3847/2041-8213/ae8c2d}, 1008, L42

\bibitem[\protect\citeauthoryear{Bradley, Harvey  \& McSween}{Bradley
  et~al.}{1997}]{bradley1997no}
Bradley J.~P.,  Harvey R.~P.,   McSween H.~Y.,  1997, \mn@doi [Nature]
  {10.1038/37257}, 390, 454

\bibitem[\protect\citeauthoryear{Bruehl \& Villarroel}{Bruehl \&
  Villarroel}{2025}]{bruehl2025transients}
Bruehl S.,  Villarroel B.,  2025, Scientific Reports, 15, 34125

\bibitem[\protect\citeauthoryear{Bruehl, Doherty, Streblyanska  \&
  Villarroel}{Bruehl et~al.}{2026}]{bruehl2026machine}
Bruehl S.,  Doherty B.,  Streblyanska A.,   Villarroel B.,  2026, \mn@doi
  [Scientific Reports] {10.1038/s41598-026-66148-2}, 16, 31890

\bibitem[\protect\citeauthoryear{Busko}{Busko}{2026a}]{busko2026searching}
Busko I.,  2026a, arXiv preprint arXiv:2603.20407

\bibitem[\protect\citeauthoryear{Busko}{Busko}{2026b}]{busko2026fast}
Busko I.,  2026b, \mn@doi [The Open Journal of Astrophysics]
  {10.33232/001c.172381}, 9

\bibitem[\protect\citeauthoryear{Cann}{Cann}{2026}]{cann2026storm}
Cann K.,  2026, arXiv preprint arXiv:2604.06234

\bibitem[\protect\citeauthoryear{Catling et~al.,}{Catling
  et~al.}{2018}]{catling2018exoplanet}
Catling D.~C.,  et~al., 2018, \mn@doi [Astrobiology] {10.1089/ast.2017.1737},
  18, 709

\bibitem[\protect\citeauthoryear{Cleland}{Cleland}{2002}]{cleland2002methodological}
Cleland C.~E.,  2002, \mn@doi [Philosophy of Science] {10.1086/342455}, 69, 474

\bibitem[\protect\citeauthoryear{Cleland}{Cleland}{2019a}]{cleland2019quest}
Cleland C.~E.,  2019a, The Quest for a Universal Theory of Life: Searching for
  Life As We Don't Know It.
Cambridge University Press, Cambridge

\bibitem[\protect\citeauthoryear{Cleland}{Cleland}{2019b}]{cleland2019moving}
Cleland C.~E.,  2019b, \mn@doi [Astrobiology] {10.1089/ast.2018.1980}, 19, 722

\bibitem[\protect\citeauthoryear{Cleland \& Wong}{Cleland \&
  Wong}{2026}]{cleland2026anomalous}
Cleland C.~E.,  Wong M.~L.,  2026, in Dick S.~J.,  ed., , Astronomy and
  Philosophy: Conceptual and Methodological Foundations and Challenges.
Cambridge University Press, Cambridge, Chapt.~12, pp 199--212,
  \mn@doi{10.1017/9781009621168}

\bibitem[\protect\citeauthoryear{Clements}{Clements}{2024}]{clements2024venus}
Clements D.~L.,  2024, \mn@doi [Proceedings of the International Astronomical
  Union] {10.1017/S1743921324001509}, 20, 43

\bibitem[\protect\citeauthoryear{Cocconi \& Morrison}{Cocconi \&
  Morrison}{1959}]{cocconi1959searching}
Cocconi G.,  Morrison P.,  1959, \mn@doi [Nature] {10.1038/184844a0}, 184, 844

\bibitem[\protect\citeauthoryear{Cordiner et~al.,}{Cordiner
  et~al.}{2022}]{cordiner2022phosphine}
Cordiner M.~A.,  et~al., 2022, Geophysical Research Letters, 49, e2022GL101055

\bibitem[\protect\citeauthoryear{Deming}{Deming}{2016}]{deming2016extraordinary}
Deming D.,  2016, \mn@doi [Philosophia] {10.1007/s11406-016-9779-7}, 44, 1319

\bibitem[\protect\citeauthoryear{Des~Marais et~al.,}{Des~Marais
  et~al.}{2008}]{desmarais2008nasa}
Des~Marais D.~J.,  et~al., 2008, \mn@doi [Astrobiology]
  {10.1089/ast.2008.0819}, 8, 715

\bibitem[\protect\citeauthoryear{Desch \& Jackson}{Desch \&
  Jackson}{2021}]{desch20211i}
Desch S.~J.,  Jackson A.~P.,  2021, Journal of Geophysical Research: Planets,
  126, e2020JE006807

\bibitem[\protect\citeauthoryear{Desch \& Jackson}{Desch \&
  Jackson}{2022}]{desch2022some}
Desch S.~J.,  Jackson A.~P.,  2022, Astrobiology, 22, 1400

\bibitem[\protect\citeauthoryear{Dick}{Dick}{1996}]{dick1996biological}
Dick S.~J.,  1996, The Biological Universe: The Twentieth-Century
  Extraterrestrial Life Debate and the Limits of Science.
Cambridge University Press, Cambridge

\bibitem[\protect\citeauthoryear{Dick}{Dick}{2013}]{dick2013discovery}
Dick S.~J.,  2013, Discovery and Classification in Astronomy: Controversy and
  Consensus.
Cambridge University Press, Cambridge

\bibitem[\protect\citeauthoryear{Dick}{Dick}{2018}]{dick2018astrobiology}
Dick S.~J.,  2018, Astrobiology, Discovery, and Societal Impact.
Cambridge University Press, Cambridge

\bibitem[\protect\citeauthoryear{Dixon}{Dixon}{1985}]{dixon1985ohio}
Dixon R.~S.,  1985, in Symposium-International Astronomical Union. pp 305--314

\bibitem[\protect\citeauthoryear{Doherty}{Doherty}{2026}]{doherty2026independent}
Doherty B.,  2026, arXiv preprint arXiv:2604.00056

\bibitem[\protect\citeauthoryear{Dyson}{Dyson}{1960}]{dyson1960search}
Dyson F.~J.,  1960, \mn@doi [Science] {10.1126/science.131.3414.1667}, 131,
  1667

\bibitem[\protect\citeauthoryear{Enriquez et~al.,}{Enriquez
  et~al.}{2018}]{enriquez2018breakthrough}
Enriquez J.~E.,  et~al., 2018, Research Notes of the AAS, 2, 9

\bibitem[\protect\citeauthoryear{Evans \& Maunder}{Evans \&
  Maunder}{1903}]{evans1903experiments}
Evans J.~E.,  Maunder E.~W.,  1903, Monthly Notices of the Royal Astronomical
  Society, 63, 488

\bibitem[\protect\citeauthoryear{Foote, Sinhadc, Mathis  \& Walker}{Foote
  et~al.}{2023}]{foote2023false}
Foote S.,  Sinhadc P.,  Mathis C.,   Walker S.~I.,  2023, \mn@doi
  [Astrobiology] {10.1089/ast.2023.0005}, 23, 1189

\bibitem[\protect\citeauthoryear{Forgan, Wright, Tarter, Korpela, Siemion,
  Alm{\'a}r  \& Piotelat}{Forgan et~al.}{2019}]{forgan2019rio}
Forgan D.,  Wright J.,  Tarter J.,  Korpela E.,  Siemion A.,  Alm{\'a}r I.,
  Piotelat E.,  2019, \mn@doi [International Journal of Astrobiology]
  {10.1017/S1473550418000162}, 18, 336

\bibitem[\protect\citeauthoryear{Garrett, Denning, Tennen  \& Oliver}{Garrett
  et~al.}{2025}]{garrett2025seti}
Garrett M.~A.,  Denning K.,  Tennen L.~I.,   Oliver C.,  2025, in 54th IAA
  Symposium on the Search for Extraterrestrial Intelligence (SETI) - The Next
  Steps, 76th International Astronautical Congress. pp 64--72,
  \mn@doi{10.52202/083077-0009}

\bibitem[\protect\citeauthoryear{Golden, Ming, Schwandt, Lauer, Socki, Morris,
  Lofgren  \& McKay}{Golden et~al.}{2001}]{golden2001simple}
Golden D.,  Ming D.~W.,  Schwandt C.~S.,  Lauer H.,  Socki R.~A.,  Morris
  R.~V.,  Lofgren G.~E.,   McKay G.~A.,  2001, American Mineralogist, 86, 370

\bibitem[\protect\citeauthoryear{Gray \& Ellingsen}{Gray \&
  Ellingsen}{2002}]{gray2002search}
Gray R.~H.,  Ellingsen S.,  2002, The Astrophysical Journal, 578, 967

\bibitem[\protect\citeauthoryear{Gray \& Marvel}{Gray \&
  Marvel}{2001}]{gray2001vla}
Gray R.~H.,  Marvel K.~B.,  2001, The Astrophysical Journal, 546, 1171

\bibitem[\protect\citeauthoryear{Greaves et~al.,}{Greaves
  et~al.}{2021a}]{greaves2021reply}
Greaves J.~S.,  et~al., 2021a, Nature Astronomy, 5, 636

\bibitem[\protect\citeauthoryear{Greaves et~al.,}{Greaves
  et~al.}{2021b}]{greaves2021phosphine}
Greaves J.~S.,  et~al., 2021b, Nature Astronomy, 5, 655

\bibitem[\protect\citeauthoryear{Greaves, Petkowski, Richards, Sousa-Silva,
  Seager  \& Clements}{Greaves et~al.}{2023}]{greaves2023comment}
Greaves J.~S.,  Petkowski J.~J.,  Richards A.~M.,  Sousa-Silva C.,  Seager S.,
   Clements D.~L.,  2023, Geophysical Research Letters, 50, e2023GL103539

\bibitem[\protect\citeauthoryear{Green, Hoehler, Neveu, Domagal-Goldman,
  Scalice  \& Voytek}{Green et~al.}{2021}]{green2021call}
Green J.,  Hoehler T.,  Neveu M.,  Domagal-Goldman S.,  Scalice D.,   Voytek
  M.,  2021, Nature, 598, 575

\bibitem[\protect\citeauthoryear{Hambly \& Blair}{Hambly \&
  Blair}{2024}]{hambly2024nature}
Hambly N.,  Blair A.,  2024, RAS Techniques and Instruments, 3, 73

\bibitem[\protect\citeauthoryear{Haqq-Misra \& Kopparapu}{Haqq-Misra \&
  Kopparapu}{2012}]{haqq2012likelihood}
Haqq-Misra J.,  Kopparapu R.~K.,  2012, Acta Astronautica, 72, 15

\bibitem[\protect\citeauthoryear{Haqq-Misra, Vidal  \&
  Profitiliotis}{Haqq-Misra et~al.}{2025}]{haqq2025projections}
Haqq-Misra J.,  Vidal C.,   Profitiliotis G.,  2025, Acta Astronautica, 229,
  831

\bibitem[\protect\citeauthoryear{Harp, Richards, Jenniskens, Shostak  \&
  Tarter}{Harp et~al.}{2019}]{harp2019radio}
Harp G.~R.,  Richards J.,  Jenniskens P.,  Shostak S.,   Tarter J.~C.,  2019,
  Acta Astronautica, 155, 51

\bibitem[\protect\citeauthoryear{Harp, Gray, Richards, Shostak  \& Tarter}{Harp
  et~al.}{2020}]{harp2020ata}
Harp G.~R.,  Gray R.~H.,  Richards J.,  Shostak G.~S.,   Tarter J.~C.,  2020,
  \mn@doi [The Astronomical Journal] {10.3847/1538-3881/aba58f}, 160, 162

\bibitem[\protect\citeauthoryear{Hayes}{Hayes}{2026}]{hayes2026independent}
Hayes Z.,  2026, arXiv preprint arXiv:2604.04810

\bibitem[\protect\citeauthoryear{Hecht et~al.,}{Hecht
  et~al.}{2009}]{hecht2009detection}
Hecht M.~H.,  et~al., 2009, \mn@doi [Science] {10.1126/science.1172466}, 325,
  64

\bibitem[\protect\citeauthoryear{Hibberd, Crowl  \& Loeb}{Hibberd
  et~al.}{2025}]{hibberd2025interstellar}
Hibberd A.,  Crowl A.,   Loeb A.,  2025, International Journal of Aerodynamic
  Control \& Aviation Mechanics, 1, 1

\bibitem[\protect\citeauthoryear{Hu et~al.,}{Hu et~al.}{2025}]{hu2025water}
Hu R.,  et~al., 2025, arXiv preprint arXiv:2507.12622

\bibitem[\protect\citeauthoryear{Jackson \& Desch}{Jackson \&
  Desch}{2021}]{jackson20211i}
Jackson A.~P.,  Desch S.~J.,  2021, Journal of Geophysical Research: Planets,
  126, e2020JE006706

\bibitem[\protect\citeauthoryear{{Kardashev}}{{Kardashev}}{1964}]{Kardashev1964}
{Kardashev} N.~S.,  1964, Soviet Astronomy, \href
  {https://ui.adsabs.harvard.edu/abs/1964SvA.....8..217K} {8, 217}

\bibitem[\protect\citeauthoryear{Kitcher}{Kitcher}{1982}]{kitcher1982abusing}
Kitcher P.,  1982, Abusing Science: The Case Against Creationism.
MIT Press, Cambridge, MA

\bibitem[\protect\citeauthoryear{Klein}{Klein}{1978}]{klein1978viking}
Klein H.~P.,  1978, \mn@doi [Icarus] {10.1016/0019-1035(78)90053-2}, 34, 666

\bibitem[\protect\citeauthoryear{Korn, Suazo, Zackrisson, Cort{\'e}s-Zuleta,
  Rains  \& Nabizadeh}{Korn et~al.}{2026}]{korn2026project}
Korn A.~J.,  Suazo M.,  Zackrisson E.,  Cort{\'e}s-Zuleta P.,  Rains A.~D.,
  Nabizadeh A.,  2026, arXiv preprint arXiv:2607.25701

\bibitem[\protect\citeauthoryear{Lakatos}{Lakatos}{1970}]{lakatos1970falsification}
Lakatos I.,  1970, in Lakatos I.,  Musgrave A.,  eds, , Criticism and the
  Growth of Knowledge.
Cambridge University Press, Cambridge, pp 91--196

\bibitem[\protect\citeauthoryear{Leighton, Murray, Sharp, Allen  \&
  Sloan}{Leighton et~al.}{1965}]{leighton1965mariner}
Leighton R.~B.,  Murray B.~C.,  Sharp R.~P.,  Allen J.~D.,   Sloan R.~K.,
  1965, \mn@doi [Science] {10.1126/science.149.3684.627}, 149, 627

\bibitem[\protect\citeauthoryear{Levin \& Straat}{Levin \&
  Straat}{1976}]{levin1976viking}
Levin G.~V.,  Straat P.~A.,  1976, \mn@doi [Science]
  {10.1126/science.194.4271.1322}, 194, 1322

\bibitem[\protect\citeauthoryear{Levin \& Straat}{Levin \&
  Straat}{2016}]{levin2016case}
Levin G.~V.,  Straat P.~A.,  2016, Astrobiology, 16, 798

\bibitem[\protect\citeauthoryear{Lingam, Haqq-Misra, Wright, Huston, Frank  \&
  Kopparapu}{Lingam et~al.}{2023}]{lingam2023technosignatures}
Lingam M.,  Haqq-Misra J.,  Wright J.~T.,  Huston M.~J.,  Frank A.,   Kopparapu
  R.,  2023, The Astrophysical Journal, 943, 27

\bibitem[\protect\citeauthoryear{Loeb}{Loeb}{2022}]{loeb2022possibility}
Loeb A.,  2022, Astrobiology, 22, 1392

\bibitem[\protect\citeauthoryear{Lowell}{Lowell}{1906}]{lowell1906mars}
Lowell P.,  1906, Mars and Its Canals.
Macmillan, New York

\bibitem[\protect\citeauthoryear{Luque, Piaulet-Ghorayeb, Radica, Xue, Zhang,
  Bean, Samra  \& Steinrueck}{Luque et~al.}{2025}]{luque2025insufficient}
Luque R.,  Piaulet-Ghorayeb C.,  Radica M.,  Xue Q.,  Zhang M.,  Bean J.,
  Samra D.,   Steinrueck M.,  2025, Astronomy \& Astrophysics, 700, A284

\bibitem[\protect\citeauthoryear{Madhusudhan, Sarkar, Constantinou, Holmberg,
  Piette  \& Moses}{Madhusudhan et~al.}{2023}]{madhusudhan2023carbon}
Madhusudhan N.,  Sarkar S.,  Constantinou S.,  Holmberg M.,  Piette A.~A.,
  Moses J.~I.,  2023, The Astrophysical Journal Letters, 956, L13

\bibitem[\protect\citeauthoryear{Madhusudhan, Constantinou, Holmberg, Sarkar,
  Piette  \& Moses}{Madhusudhan et~al.}{2025}]{madhusudhan2025new}
Madhusudhan N.,  Constantinou S.,  Holmberg M.,  Sarkar S.,  Piette A.~A.,
  Moses J.~I.,  2025, The Astrophysical Journal Letters, 983, L40

\bibitem[\protect\citeauthoryear{McKay et~al.,}{McKay
  et~al.}{1996}]{mckay1996search}
McKay D.~S.,  et~al., 1996, Science, 273, 924

\bibitem[\protect\citeauthoryear{Meadows et~al.,}{Meadows
  et~al.}{2022}]{meadows2022community}
Meadows V.,  et~al., 2022, arXiv preprint arXiv:2210.14293

\bibitem[\protect\citeauthoryear{M{\'e}ndez et~al.,}{M{\'e}ndez
  et~al.}{2025}]{mendez2025arecibo}
M{\'e}ndez A.,  et~al., 2025, arXiv preprint arXiv:2508.10657

\bibitem[\protect\citeauthoryear{M{\'e}ndez, Dixon  \& Childers}{M{\'e}ndez
  et~al.}{2026a}]{mendez2026ohio}
M{\'e}ndez A.,  Dixon R.~S.,   Childers R.~K.,  2026a, arXiv preprint
  arXiv:2606.11102

\bibitem[\protect\citeauthoryear{M{\'e}ndez, Ortiz~Ceballos  \&
  Zuluaga}{M{\'e}ndez et~al.}{2026b}]{mendez2024arecibo}
M{\'e}ndez A.,  Ortiz~Ceballos K.,   Zuluaga J.~I.,  2026b, \mn@doi [The
  Astrophysical Journal] {10.3847/1538-4357/ae8d24}, 1013, 187

\bibitem[\protect\citeauthoryear{Micheli, Farnocchia, Meech, Buie, Hainaut,
  Prialnik  et~al.}{Micheli et~al.}{2018}]{micheli2018non}
Micheli M.,  Farnocchia D.,  Meech K.~J.,  Buie M.~W.,  Hainaut O.~R.,
  Prialnik D.,   et~al., 2018, \mn@doi [Nature] {10.1038/s41586-018-0254-4},
  559, 223

\bibitem[\protect\citeauthoryear{Mogul, Limaye, Way  \& Cordova}{Mogul
  et~al.}{2021}]{mogul2021venus}
Mogul R.,  Limaye S.~S.,  Way M.~J.,   Cordova J.~A.,  2021, \mn@doi
  [Geophysical Research Letters] {10.1029/2020GL091327}, 48, e2020GL091327

\bibitem[\protect\citeauthoryear{Navarro-Gonz{\'a}lez, Vargas, de~la Rosa, Raga
   \& McKay}{Navarro-Gonz{\'a}lez et~al.}{2010}]{navarro2010reanalysis}
Navarro-Gonz{\'a}lez R.,  Vargas E.,  de~la Rosa J.,  Raga A.~C.,   McKay
  C.~P.,  2010, Journal of Geophysical Research: Planets, 115, E12010

\bibitem[\protect\citeauthoryear{Neveu, Hays, Voytek, New  \& Schulte}{Neveu
  et~al.}{2018}]{neveu2018ladder}
Neveu M.,  Hays L.~E.,  Voytek M.~A.,  New M.~H.,   Schulte M.~D.,  2018,
  \mn@doi [Astrobiology] {10.1089/ast.2017.1773}, 18, 1375

\bibitem[\protect\citeauthoryear{Omran, Oze, Jackson, Mehta, Barge, Bada  \&
  Pasek}{Omran et~al.}{2021}]{omran2021phosphine}
Omran A.,  Oze C.,  Jackson B.,  Mehta C.,  Barge L.~M.,  Bada J.,   Pasek
  M.~A.,  2021, Astrobiology, 21, 1264

\bibitem[\protect\citeauthoryear{Pica-Ciamarra, Madhusudhan, Cooke,
  Constantinou  \& Binet}{Pica-Ciamarra et~al.}{2026}]{pica2026systematic}
Pica-Ciamarra L.,  Madhusudhan N.,  Cooke G.~J.,  Constantinou S.,   Binet M.,
  2026, \mn@doi [The Astrophysical Journal Letters] {10.3847/2041-8213/ae5dcc},
  1002, L34

\bibitem[\protect\citeauthoryear{Popper}{Popper}{1959}]{popper1959logic}
Popper K.~R.,  1959, The Logic of Scientific Discovery.
Hutchinson, London

\bibitem[\protect\citeauthoryear{Popper}{Popper}{1963}]{popper1963conjectures}
Popper K.~R.,  1963, Conjectures and Refutations: The Growth of Scientific
  Knowledge.
Routledge and Kegan Paul, London

\bibitem[\protect\citeauthoryear{Quinn, Martucci, Miller, Bryson, Grunthaner
  \& Grunthaner}{Quinn et~al.}{2013}]{quinn2013perchlorate}
Quinn R.~C.,  Martucci H. F.~H.,  Miller S.~R.,  Bryson C.~E.,  Grunthaner
  F.~J.,   Grunthaner P.~J.,  2013, \mn@doi [Astrobiology]
  {10.1089/ast.2013.0999}, 13, 515

\bibitem[\protect\citeauthoryear{Ren, Garrett  \& Siemion}{Ren
  et~al.}{2024}]{ren2024background}
Ren T.,  Garrett M.~A.,   Siemion A. P.~V.,  2024, \mn@doi [Research Notes of
  the AAS] {10.3847/2515-5172/ad5017}, 8, 145

\bibitem[\protect\citeauthoryear{Ren, Garrett  \& Siemion}{Ren
  et~al.}{2025}]{ren2025high}
Ren T.,  Garrett M.~A.,   Siemion A. P.~V.,  2025, \mn@doi [Monthly Notices of
  the Royal Astronomical Society: Letters] {10.1093/mnrasl/slaf006}, 538, L56

\bibitem[\protect\citeauthoryear{Ren, Garrett, Zackrisson, Korn, Siemion,
  Wright  \& Brandeker}{Ren et~al.}{2026}]{ren2026archival}
Ren T.,  Garrett M.~A.,  Zackrisson E.,  Korn A.~J.,  Siemion A. P.~V.,  Wright
  J.~T.,   Brandeker A.,  2026, \mn@doi [Monthly Notices of the Royal
  Astronomical Society] {10.1093/mnras/stag1558}, 554, stag1558

\bibitem[\protect\citeauthoryear{Satybaldiev, Linares  \&
  Vecchiotti}{Satybaldiev et~al.}{2026}]{satybaldiev2026gamma}
Satybaldiev M.,  Linares M.,   Vecchiotti V.,  2026, \mn@doi [The Astrophysical
  Journal] {10.3847/1538-4357/ae2ff4}, 998, 94

\bibitem[\protect\citeauthoryear{Schiaparelli}{Schiaparelli}{1878}]{schiaparelli1878osservazioni}
Schiaparelli G.~V.,  1878, Atti della Reale Accademia dei Lincei, 2, 308

\bibitem[\protect\citeauthoryear{Schwieterman et~al.,}{Schwieterman
  et~al.}{2018}]{schwieterman2018exoplanet}
Schwieterman E.~W.,  et~al., 2018, Astrobiology, 18, 663

\bibitem[\protect\citeauthoryear{Seager et~al.,}{Seager
  et~al.}{2022}]{seager2022venus}
Seager S.,  et~al., 2022, Aerospace, 9, 385

\bibitem[\protect\citeauthoryear{Seager, Welbanks, Ellerbroek, Bains  \&
  Petkowski}{Seager et~al.}{2025}]{seager2025prospects}
Seager S.,  Welbanks L.,  Ellerbroek L.,  Bains W.,   Petkowski J.~J.,  2025,
  \mn@doi [Proceedings of the National Academy of Sciences]
  {10.1073/pnas.2416188122}, 122, e2416188122

\bibitem[\protect\citeauthoryear{Sheikh et~al.,}{Sheikh
  et~al.}{2021}]{sheikh2021analysis}
Sheikh S.~Z.,  et~al., 2021, Nature Astronomy, 5, 1153

\bibitem[\protect\citeauthoryear{Siraj \& Loeb}{Siraj \&
  Loeb}{2022}]{siraj2022mass}
Siraj A.,  Loeb A.,  2022, New Astronomy, 92, 101730

\bibitem[\protect\citeauthoryear{Smith \& Mathis}{Smith \&
  Mathis}{2023}]{smith2023life}
Smith H.~B.,  Mathis C.,  2023, \mn@doi [BioEssays] {10.1002/bies.202300050},
  45, 2300050

\bibitem[\protect\citeauthoryear{Smith et~al.,}{Smith
  et~al.}{2021}]{smith2021radio}
Smith S.,  et~al., 2021, Nature Astronomy, 5, 1148

\bibitem[\protect\citeauthoryear{Solano, Villarroel  \& Rodrigo}{Solano
  et~al.}{2022}]{solano2022discovering}
Solano E.,  Villarroel B.,   Rodrigo C.,  2022, \mn@doi [Monthly Notices of the
  Royal Astronomical Society] {10.1093/mnras/stac1552}, 515, 1380

\bibitem[\protect\citeauthoryear{Sousa-Silva, Seager, Ranjan, Petkowski, Zhan,
  Hu  \& Bains}{Sousa-Silva et~al.}{2020}]{sousa2020phosphine}
Sousa-Silva C.,  Seager S.,  Ranjan S.,  Petkowski J.~J.,  Zhan Z.,  Hu R.,
  Bains W.,  2020, Astrobiology, 20, 235

\bibitem[\protect\citeauthoryear{Spacek, Abraham  \& Benner}{Spacek
  et~al.}{2026}]{spacek2026technical}
Spacek J.,  Abraham C.~A.,   Benner S.~A.,  2026, arXiv preprint
  arXiv:2610.30368

\bibitem[\protect\citeauthoryear{Spiegel \& Turner}{Spiegel \&
  Turner}{2012}]{spiegel2012bayesian}
Spiegel D.~S.,  Turner E.~L.,  2012, \mn@doi [Proceedings of the National
  Academy of Sciences] {10.1073/pnas.1111694108}, 109, 395

\bibitem[\protect\citeauthoryear{Steele, Benning, Wirth, Schreiber, Araki,
  McCubbin  et~al.}{Steele et~al.}{2022}]{steele2022organic}
Steele A.,  Benning L.~G.,  Wirth R.,  Schreiber A.,  Araki T.,  McCubbin
  F.~M.,   et~al., 2022, \mn@doi [Science] {10.1126/science.abg7905}, 375, 172

\bibitem[\protect\citeauthoryear{Stevenson et~al.,}{Stevenson
  et~al.}{2025}]{stevenson2025k2}
Stevenson K.~B.,  et~al., 2025, The Astronomical Journal, 170, 257

\bibitem[\protect\citeauthoryear{Suazo, Zackrisson, Mahto, Lundell, Nettelblad,
  Korn, Wright  \& Majumdar}{Suazo et~al.}{2024}]{suazo2024project}
Suazo M.,  Zackrisson E.,  Mahto P.~K.,  Lundell F.,  Nettelblad C.,  Korn
  A.~J.,  Wright J.~T.,   Majumdar S.,  2024, Monthly Notices of the Royal
  Astronomical Society, 531, 695

\bibitem[\protect\citeauthoryear{Thomas-Keprta, Clemett, McKay, Gibson  \&
  Wentworth}{Thomas-Keprta et~al.}{2009}]{thomas2009origins}
Thomas-Keprta K.~L.,  Clemett S.~J.,  McKay D.~S.,  Gibson E.~K.,   Wentworth
  S.~J.,  2009, \mn@doi [Geochimica et Cosmochimica Acta]
  {10.1016/j.gca.2009.05.064}, 73, 6631

\bibitem[\protect\citeauthoryear{Tingay et~al.,}{Tingay
  et~al.}{2018}]{tingay2018serendipitous}
Tingay S.,  et~al., 2018, The Astrophysical Journal, 857, 11

\bibitem[\protect\citeauthoryear{Truong \& Lunine}{Truong \&
  Lunine}{2021}]{truong2021volcanically}
Truong N.,  Lunine J.,  2021, Proceedings of the National Academy of Sciences,
  118, e2021689118

\bibitem[\protect\citeauthoryear{Tsai, Innes, Wogan  \& Schwieterman}{Tsai
  et~al.}{2024}]{tsai2024biogenic}
Tsai S.-M.,  Innes H.,  Wogan N.~F.,   Schwieterman E.~W.,  2024, The
  Astrophysical Journal Letters, 966, L24

\bibitem[\protect\citeauthoryear{Vickers, Cowie, Dick, Gillen, Jeancolas,
  Rothschild  et~al.}{Vickers et~al.}{2023}]{vickers2023confidence}
Vickers P.,  Cowie C.,  Dick S.~J.,  Gillen C.,  Jeancolas C.,  Rothschild
  L.~J.,   et~al., 2023, \mn@doi [Astrobiology] {10.1089/ast.2022.0084}, 23,
  1202

\bibitem[\protect\citeauthoryear{Vidal}{Vidal}{2016}]{vidal2016stellivore}
Vidal C.,  2016, Acta Astronautica, 128, 251

\bibitem[\protect\citeauthoryear{Vidal}{Vidal}{2019}]{vidal2019energy}
Vidal C.,  2019, in Life in the Universe: Big History, SETI and the Future of
  Humankind. IBHA \& INAF-IASF MI Symposium. pp 15--16

\bibitem[\protect\citeauthoryear{Vidal}{Vidal}{2024}]{vidal2024spider}
Vidal C.,  2024, Journal of the British Interplanetary Society, 77, 156

\bibitem[\protect\citeauthoryear{Vidal}{Vidal}{2026}]{vidal_2026_20286976}
Vidal C.,  2026, Spider Stellar Engine: The Heating and Exhaust Cycle, Poster,
  Zenodo, \mn@doi{10.5281/zenodo.20286976}

\bibitem[\protect\citeauthoryear{Villanueva et~al.,}{Villanueva
  et~al.}{2021}]{villanueva2021no}
Villanueva G.~L.,  et~al., 2021, Nature Astronomy, 5, 631

\bibitem[\protect\citeauthoryear{Villarroel et~al.,}{Villarroel
  et~al.}{2021}]{villarroel2021exploring}
Villarroel B.,  et~al., 2021, Scientific Reports, 11, 12794

\bibitem[\protect\citeauthoryear{Villarroel, Mattsson, Guergouri, Solano,
  Geier, Dom  \& Ward}{Villarroel et~al.}{2022}]{villarroel2022glint}
Villarroel B.,  Mattsson L.,  Guergouri H.,  Solano E.,  Geier S.,  Dom O.~N.,
   Ward M.~J.,  2022, Acta Astronautica, 194, 106

\bibitem[\protect\citeauthoryear{Villarroel, Solano  \& Marcy}{Villarroel
  et~al.}{2025a}]{villarroel2025image}
Villarroel B.,  Solano E.,   Marcy G.~W.,  2025a, arXiv preprint
  arXiv:2507.15896

\bibitem[\protect\citeauthoryear{Villarroel et~al.,}{Villarroel
  et~al.}{2025b}]{villarroel2025aligned}
Villarroel B.,  et~al., 2025b, Publications of the Astronomical Society of the
  Pacific, 137, 104504

\bibitem[\protect\citeauthoryear{Villarroel, Streblyanska, Bruehl  \&
  Geier}{Villarroel et~al.}{2026a}]{villarroel2026response}
Villarroel B.,  Streblyanska A.,  Bruehl S.,   Geier S.,  2026a, arXiv preprint
  arXiv:2602.15171

\bibitem[\protect\citeauthoryear{Villarroel, Streblyanska, Guergouri, Doherty,
  Shultz  \& Bruehl}{Villarroel et~al.}{2026b}]{villarroel2026modelling}
Villarroel B.,  Streblyanska A.,  Guergouri H.,  Doherty B.,  Shultz M.,
  Bruehl S.,  2026b, arXiv preprint arXiv:2609.05105

\bibitem[\protect\citeauthoryear{Wallace}{Wallace}{1907}]{wallace1907mars}
Wallace A.~R.,  1907, Is Mars Habitable?.
Macmillan, London

\bibitem[\protect\citeauthoryear{Watters, Domin{\'e}, Little, Pratt, Knuth  \&
  Szenher}{Watters et~al.}{2026}]{watters2026critical}
Watters W.~A.,  Domin{\'e} L.,  Little S.,  Pratt C.,  Knuth K.~H.,   Szenher
  M.,  2026, \mn@doi [Publications of the Astronomical Society of Australia]
  {10.1017/pasa.2026.10230}, 43, e133

\bibitem[\protect\citeauthoryear{Welbanks et~al.,}{Welbanks
  et~al.}{2026}]{welbanks2026challenges}
Welbanks L.,  et~al., 2026, Nature Astronomy, 10, 234

\bibitem[\protect\citeauthoryear{Wright, Kanodia  \& Lubar}{Wright
  et~al.}{2018}]{wright2018much}
Wright J.~T.,  Kanodia S.,   Lubar E.,  2018, \mn@doi [The Astronomical
  Journal] {10.3847/1538-3881/aae099}, 156, 260

\bibitem[\protect\citeauthoryear{Wright, Haqq-Misra, Frank, Kopparapu, Lingam
  \& Sheikh}{Wright et~al.}{2022}]{wright2022case}
Wright J.~T.,  Haqq-Misra J.,  Frank A.,  Kopparapu R.,  Lingam M.,   Sheikh
  S.~Z.,  2022, \mn@doi [The Astrophysical Journal Letters]
  {10.3847/2041-8213/ac5824}, 927, L30

\bibitem[\protect\citeauthoryear{Yang \& Villarroel}{Yang \&
  Villarroel}{2026}]{yang2026microscopy}
Yang J.,  Villarroel B.,  2026, arXiv preprint arXiv:2608.26371

\bibitem[\protect\citeauthoryear{Zackrisson, Bik, Ali~Asgar, Curtis, Wright,
  Ren  et~al.}{Zackrisson et~al.}{2026}]{zackrisson2026project}
Zackrisson E.,  Bik A.,  Ali~Asgar A.,  Curtis O.,  Wright J.~T.,  Ren T.,
  et~al., 2026, arXiv preprint arXiv:2607.09460

\makeatother
\end{thebibliography}

\end{document}